%% file: main.tex
\documentclass[conference]{IEEEtran}
\IEEEoverridecommandlockouts

\usepackage[T1]{fontenc}
\usepackage[utf8]{inputenc}
\usepackage{microtype}
\usepackage{booktabs}
\usepackage{multirow}
\usepackage{amssymb}
\usepackage{array}
\usepackage{graphicx}
\usepackage{xcolor}
\usepackage{listings}
\usepackage{tikz}
\usetikzlibrary{arrows.meta,positioning,fit,calc}
\usepackage{flushend}
\usepackage{url}
\usepackage{cite}
\usepackage[inline]{enumitem}
\usepackage{amsmath}

\definecolor{jsonblue}{RGB}{36,113,163}
\definecolor{jsonred}{RGB}{162,57,43}
\definecolor{jsongreen}{RGB}{30,132,73}
\definecolor{jsongray}{RGB}{232, 232, 232}
\lstdefinelanguage{json}{
    basicstyle=\ttfamily\small,
    numbers=left,
    numberstyle=\scriptsize\color{jsonblue},
    stepnumber=1,
    numbersep=2pt,
    showstringspaces=false,
    breaklines=true,
    backgroundcolor=\color{jsongray},
    tabsize=2,
    captionpos=b,
    string=[s]{"}{"},
    stringstyle=\color{jsonred},
    morekeywords={true,false,null},
    keywordstyle=\color{jsonblue}\bfseries
}

\title{Unified remote lifecycle management of kernel-level network programs}

\author{
\IEEEauthorblockN{
Abdeljabbar Ennajadi\IEEEauthorrefmark{1},
Daniele Canavese\IEEEauthorrefmark{2},
Matteo Repetto\IEEEauthorrefmark{2}
}
\IEEEauthorblockA{
\IEEEauthorrefmark{1}Department of Control and Computer Engineering,
Politecnico di Torino, Turin, Italy
}
\IEEEauthorblockA{
\IEEEauthorrefmark{2}CNR-IMATI, Genoa, Italy
}
\thanks{\copyright~2026 IEEE. Personal use of this material is permitted. Permission from IEEE must be obtained for all other uses, in any current or future media, including reprinting/republishing this material for advertising or promotional purposes, creating new collective works, for resale or redistribution to servers or lists, or reuse of any copyrighted component of this work in other works.

This is the accepted version of the paper: A.~Ennajadi, D.~Canavese, and M.~Repetto, ``Unified Remote Lifecycle Management of Kernel-Level Network Programs,'' in \emph{2026 IEEE 17th International Conference on Cloud Computing Technology and Science (CloudCom)}, 2026. The final published version is available at IEEE Xplore: https://doi.org/10.1109/CloudCom71355.2026.00069.}
}

\begin{document}
\maketitle

\begin{abstract}
    Extended Berkeley Packet Filter (eBPF) programs are increasingly used for networking, observability, and security in cloud systems, but their deployment is commonly controlled through tool-specific interfaces. This paper presents an Open Command and Control (OpenC2) actuator profile and a prototype consumer for remotely managing the lifecycle of eBPF network programs. The profile supports capability discovery, artifact transfer, attachment, inspection, and program detachment. The implementation supports the Linux Traffic Control (TC) hook, persists ownership and attachment metadata, prepares interfaces with the \lstinline{clsact} queuing discipline, and constrains privileged command execution through token validation, an allowlisted command surface, and shell-free process invocation. We validate the prototype through recorded end-to-end executions of the complete eBPF lifecycle and all evaluated operations completed successfully. Mean end-to-end latency ranged from 17.7 ms for query operations to 135.4 ms for artifact transfer. For create, query, and delete operations, OpenC2 introduced an additional 15–42 ms relative to native \lstinline{tc}. These measurements provide a controlled local baseline for the management-plane cost of the proposed abstraction.
\end{abstract}


\input{intro}
\input{background}
\input{requirements}
\input{profile}
\input{evaluation}
\input{discussion}
\input{conclusion}

\section*{Acknowledgments}

This project has received funding from the European Union’s Horizon Europe Research and Innovation Programme under grant agreement No. 101168144. The views and opinions expressed are those of the authors only and do not necessarily reflect those of the European Union or the European Cybersecurity Competence Centre. Neither the European Union nor the granting authority can be held responsible.

\bibliographystyle{IEEEtran}
\bibliography{references}

\end{document}

%% file: intro.tex
\section{Introduction}

Cloud platforms increasingly rely on eBPF (extended Berkeley Packet Filter) to execute verifier-checked programs at kernel hooks for packet processing, telemetry, policy enforcement, and runtime security. The eBPF runtime combines a compact instruction set, a verifier, maps for state exchange, and optional just-in-time compilation, allowing kernel behavior to be extended without conventional kernel modules \cite{sharaf2022ebpf,kernelverifier}. Production deployments, however, require more than loading bytecode. Operators must distribute program artifacts, select hooks and interfaces, manage attachments, discover capabilities, inspect active state, associate resources with their owners, and recover consistently from failures.

Existing systems address several aspects of eBPF management. NetEdit provides fleet-scale orchestration and object management for eBPF network functions \cite{benson2024netedit}; bpfman provides lifecycle management for Linux and Kubernetes \cite{bpfman}; and Wasm-bpf targets packaging and portability across heterogeneous cloud environments \cite{zheng2024wasmbpf}. These solutions, however, expose technology-specific control interfaces. Consequently, a security orchestrator managing firewalls, endpoint controls, and other defenses must integrate a separate eBPF API. This coupling is undesirable in heterogeneous environments, where the control plane should express security operations independently of the implementation used by each endpoint.

Open Command and Control (OpenC2) defines a producer--consumer language for expressing cyber-defense operations \cite{openc2lang,mavroeidis2020openc2}. An OpenC2 command contains an action, a target, and some optional arguments, while actuator profiles specialize these elements for a particular technology class. Existing profiles cover functions such as stateless packet filtering \cite{openc2slpf}, but none define the lifecycle of eBPF programs. An OpenC2 producer therefore cannot currently discover, install, inspect, or remove eBPF network programs through the same semantic interface used for other security functions.

This paper investigates the following question: \emph{can the eBPF network-program lifecycle be represented and implemented through a compact, typed OpenC2 actuator profile with limited control-plane overhead?} We address this question by defining a candidate profile, its implementation (named OpenC2-eBPF) and a prototype consumer using the otupy OpenC2 framework \cite{repetto2025otupy}. The scope is deliberately limited to Linux Traffic Control (TC) programs on a single consumer host, focusing on lifecycle management rather than packet-processing performance.

The research relevance is twofold. First, eBPF lifecycle management requires operations on executable kernel artifacts, attachment points, and persistent ownership state that are not represented by existing OpenC2 profiles. This makes it a useful case for investigating whether the OpenC2 action–target abstraction can be extended beyond policy-oriented security functions while retaining a compact and interoperable command model. Second, separating these lifecycle semantics from the execution backend provides a common producer-facing contract that can, in principle, be implemented over different local eBPF management mechanisms without modifying the orchestration logic.

The main contributions of this paper are:

\begin{itemize}
  \item an OpenC2 actuator profile covering eBPF capability discovery, artifact transfer, attachment, inspection, and detachment through a small set of standard actions;
  \item a stateful TC consumer providing ownership-aware lifecycle management and constrained execution of privileged native commands; and
  \item an end-to-end experimental evaluation assessing functional correctness and characterizing the control-plane overhead introduced by OpenC2 relative to native TC operations.
\end{itemize}

The source code is freely available online\footnote{\url{https://github.com/mattereppe/otupy}}.

The remainder of the paper is organized as follows. Section~\ref{sec:background} introduces the relevant background on eBPF lifecycle management and OpenC2, and positions the proposed approach relative to related work. Section~\ref{sec:requirements} defines the design requirements of the profile, while Section~\ref{sec:profile} presents the OpenC2-eBPF command model, lifecycle semantics, and prototype architecture. Section~\ref{sec:evaluation} evaluates functional correctness and control-plane performance. Section~\ref{sec:discussion} discusses the results, security considerations, and threats to validity. Finally, Section~\ref{sec:conclusion} concludes the paper and outlines future work.

%% file: background.tex
\section{Background and related work}\label{sec:background}

This section provides the technical background on eBPF lifecycle management and OpenC2 and positions the proposed approach relative to existing eBPF management and orchestration systems.

\subsection{eBPF lifecycle}

An eBPF program is compiled to bytecode and submitted to the kernel before execution. At this stage, the eBPF verifier, part of the Linux kernel, statically analyzes the program to ensure that it satisfies the kernel's safety constraints. In particular, it tracks register and stack states across control-flow paths and checks properties such as valid memory accesses, type-safe register use, and permitted helper calls \cite{kernelverifier}. The verifier does not establish functional correctness, but determines whether the program can be safely admitted for execution in the kernel. Its correctness is therefore part of the eBPF security boundary, and prior work has shown that verifier validation remains a nontrivial security problem \cite{sun2024verifier}.

Once accepted, an eBPF program can be attached to kernel hooks such as Traffic Control (TC), XDP (eXpress Data Path), tracepoints, or kprobes. Maps provide persistent or shared state between eBPF programs and user-space applications. This model enables efficient in-kernel processing, including high-performance networking with XDP \cite{hoiland2018xdp}, but also introduces a privileged lifecycle that must be explicitly managed.

For TC programs, lifecycle management requires selecting a network interface and traffic direction, preparing the appropriate queuing discipline, loading the object code, attaching the selected program, inspecting active filters, and eventually removing the attachment. Native utilities such as \lstinline{tc}, \lstinline{ip}, and \lstinline{bpftool} expose these operations, while \lstinline{libbpf} provides a programmatic interface to the eBPF subsystem \cite{libbpf}. These mechanisms provide the primitives for local eBPF management, but do not define a technology-neutral remote command model or producer-level ownership semantics.

\subsection{eBPF management}

Several systems abstract eBPF management beyond low-level kernel interfaces. NetEdit supports the composition and lifecycle management of eBPF network functions across large server fleets; its separation between policies and programs, together with its explicit object model, highlights the need to manage state beyond individual kernel attachments \cite{benson2024netedit}. bpfman similarly abstracts program loading, attachment, and pin management behind a dedicated lifecycle service and
provides integration with Kubernetes environments \cite{bpfman}. Wasm-bpf addresses a different concern, namely portability across heterogeneous environments, by combining eBPF programs and user-space control logic with WebAssembly-based packaging \cite{zheng2024wasmbpf}.

These approaches are complementary to the one proposed in this paper. Their abstractions primarily define how eBPF programs are \emph{deployed and managed} on the target system. OpenC2-eBPF instead defines how a cyber-defense controller expresses \emph{lifecycle operations} through a technology-neutral command model. Consequently, an existing lifecycle manager such as bpfman could serve as the execution backend for an OpenC2 Consumer without changing the command vocabulary exposed to the Producer. Our prototype uses native \lstinline{tc} operations as the execution back end, keeping the
implementation deliberately simple in order to isolate and evaluate the OpenC2 control layer. Table~\ref{tab:related} summarizes the positioning of OpenC2-eBPF with respect to representative eBPF lifecycle mechanisms; in the table C2 (Command-and-Control) denotes a technology-neutral cyber-defense command vocabulary rather than a system-specific management API.

\begin{table}[ht]
    \centering
    \caption{Comparison with related eBPF management approaches.}
    \label{tab:related}
    \footnotesize
    \setlength{\tabcolsep}{5pt}
    \begin{tabular}{lp{2.0cm}p{2.1cm}p{1.5cm}}
        \toprule
        \textsc{system} & \textsc{scope} & \textsc{type} & \textsc{deployment}\\
        \midrule
        \lstinline{tc}/\lstinline{libbpf} &
        host-level loading and attachment &
        utility/library API &
        Linux host\\
        bpfman \cite{bpfman} &
        program lifecycle management &
        lifecycle service &
        Linux and Kubernetes\\
        NetEdit \cite{benson2024netedit} &
        fleet-scale network-function orchestration &
        orchestration platform &
        server fleets\\
        Wasm-bpf \cite{zheng2024wasmbpf} &
        portable packaging and execution &
        runtime framework &
        cloud environments\\
        \cmidrule(lr){1-4}
        OpenC2-eBPF &
        cyber-defense lifecycle control &
        actuator service &
        Linux host\\
        \bottomrule
    \end{tabular}
\end{table}

\subsection{OpenC2}

\begin{figure*}[ht]
    \centering
    \includegraphics[width=0.8\linewidth]{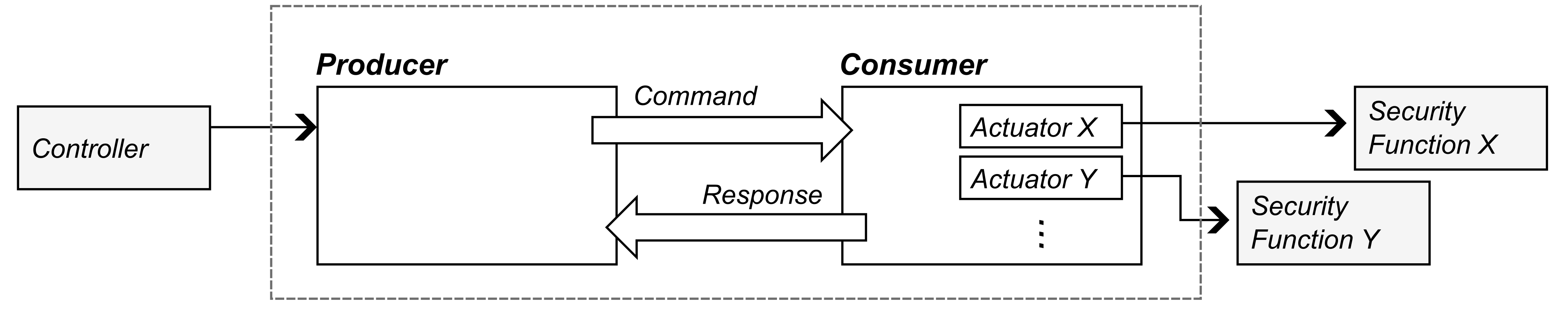}
    \caption{Architecture of a generic OpenC2 scenario.}
    \label{fig:openc2}
\end{figure*}

Open Command and Control (OpenC2) is a suite of specifications for expressing commands and responses between cyber-defense components \cite{openc2lang,mavroeidis2020openc2}. Figure~\ref{fig:openc2} reports the general architecture of an OpenC2-based infrastructure.

Its architecture distinguishes a \emph{producer}, which issues a command, from a \emph{consumer}, which receives the command and invokes the corresponding security function. This separation allows the producer to specify the desired operation without depending on the local utility, library, or implementation used by the consumer.

The security function controlled through OpenC2 is managed by a back-end entity referred to as an
\emph{actuator}. An actuator represents a class of cyber-defense capabilities, such as packet filtering, endpoint protection, or, in this work, eBPF program management. A consumer may expose one or more actuators and translate the OpenC2 commands addressed to them into technology-specific operations. Thus, the consumer is the command-processing endpoint, whereas the actuator denotes the security capability being controlled.

At the language level, an OpenC2 command identifies an \emph{action} to be performed on a \emph{target}, together with optional arguments and technology-specific information \cite{openc2lang}. Actions express operations such as querying, updating, or deleting, whereas targets identify the object on which the operation applies. Arguments refine command execution with additional parameters. This structured action--target model is particularly relevant to eBPF lifecycle management because it permits operational intent to be represented independently from native commands such as \texttt{tc}.

The generic language is specialized through actuator profiles. A \emph{profile} identifies the actions and targets relevant to a class of security functions, defines any required extension types and arguments, constrains the valid action--target combinations, and specifies their expected behavior
\cite{openc2profileprocess}. Profiles therefore serve as the semantic contract between producers and consumers: two implementations may use different internal mechanisms while remaining interoperable at the OpenC2 command layer.

OpenC2 deliberately separates these command semantics from message transfer. Transfer specifications define how OpenC2 messages are conveyed, while the language and actuator profile determine what those messages mean. For example, the HTTPS transfer specification defines the exchange of OpenC2 messages over HTTP, protected by TLS, and uses JSON as the default serialization format \cite{openc2https}. Consequently, an actuator profile need not embed transport-specific concerns in its lifecycle model, and the same profile can, in principle, be used with different compliant transfer mechanisms.

The closest standardized analog to the proposed profile is the Stateless Packet Filtering profile, which defines operations for controlling packet-filtering behavior \cite{openc2slpf,catenaro2026crossplatform}. Its commands manipulate filtering policy, however, rather than the lifecycle of executable kernel artifacts. Managing eBPF programs requires additional semantics: a producer must be able to transfer an object, identify its attachment point, create and inspect an attachment, and subsequently remove it. OpenC2-eBPF therefore defines an eBPF target and its associated lifecycle semantics, rather than overloading packet-filtering targets. The resulting profile places eBPF management within the same command-and-control model used for other cyber-defense functions while leaving the underlying execution mechanism to the Consumer.

%% file: requirements.tex
\section{Requirements}\label{sec:requirements}

The eBPF actuator profile is designed around five requirements:

\begin{enumerate}[label=\(\text{R}_{\arabic*}\), leftmargin=*]
    \item \emph{Lifecycle completeness.}
    A Producer must be able to discover supported capabilities, transfer a program artifact, attach it, inspect the resulting state, and detach it. These operations must compose into a consistent end-to-end lifecycle.
    \item \emph{Semantic separation.}
    The target identifies \emph{what} eBPF program is being managed, while arguments specify \emph{how} and \emph{where} it is attached. This preserves the OpenC2 separation between the object of an operation and its execution parameters.
    \item \emph{State consistency and ownership.}
    The Consumer must persist sufficient metadata to associate subsequent query and delete operations with the corresponding kernel attachment. State records are associated with the originating Producer so that inventory returned at the application layer can be scoped accordingly.
    \item \emph{Constrained privileged execution.}
    Attaching eBPF programs requires elevated Linux privileges. Message-controlled values must therefore not be translated into unrestricted shell input, and the set of native operations exposed by the Consumer must remain explicit, minimal, and auditable.
    \item \emph{Extensibility.}
    The profile should accommodate additional eBPF hooks and execution back ends without changing the lifecycle actions exposed to the Producer.
\end{enumerate}

The current prototype supports TC ingress and egress attachments only. The consumer is assumed to run on a Linux endpoint where deployment-level authentication and authorization mechanisms have already established the producer's identity.

In a cloud deployment, the OpenC2 producer may reside in a security orchestration or control service, while the consumer runs as a privileged node agent or as a narrowly scoped host service. The profile is not responsible for workload scheduling or for deciding which nodes should receive a program; such decisions remain with the orchestrator. Instead, it defines a uniform execution contract once an endpoint has been selected.

A representative lifecycle is therefore:
\begin{enumerate*}
    \item query the capabilities of candidate nodes;
    \item transfer an approved artifact;
    \item create an attachment on the selected interface and direction;
    \item query the resulting state;
    \item delete the attachment during rollback or policy withdrawal.
\end{enumerate*}

This separation is particularly useful in heterogeneous cloud environments. Endpoint selection may depend on Kubernetes labels, virtual-machine metadata, or an external asset inventory, while the eBPF lifecycle commands retain the same semantics.

%% file: profile.tex
\section{Profile}\label{sec:profile}

This section defines the proposed OpenC2-eBPF actuator profile, including its command model, lifecycle semantics, state management, and conformance requirements.

\subsection{Actions, targets, and arguments}

Table~\ref{tab:matrix} defines the valid action--target pairs of the profile. The profile reuses the standard OpenC2 actions \lstinline{query}, \lstinline{copy}, \lstinline{create}, and \lstinline{delete}. The \lstinline{features} and \lstinline{artifact} targets are reused from the OpenC2 language, while the profile introduces the extension target \lstinline{x-ebpf:eBPF_program}. This target represents an eBPF program and may include a \lstinline{file} field (of type \lstinline{ProgramFile}) that identifies its source or object artifact.

\begin{table}[ht]
    \centering
    \caption{Valid action--target pairs.}
    \label{tab:matrix}
    \footnotesize
    \setlength{\tabcolsep}{4pt}
    \begin{tabular}{lcccc}
        \toprule
        \textsc{target} & \textsc{query} & \textsc{copy} & \textsc{create} & \textsc{delete}\\
        \midrule
        \lstinline{features} & \checkmark & -- & -- & --\\
        \lstinline{artifact} & -- & \checkmark & -- & --\\
        \lstinline{x-ebpf:eBPF_program} & \checkmark & -- & \checkmark & \checkmark\\
        \bottomrule
    \end{tabular}
\end{table}

A \lstinline{ProgramFile} specifies a file name and a consumer-side path, together with an optional program section and an optional URI indicator. The prototype accepts the extensions \lstinline{.c}, \lstinline{.o}, \lstinline{.bpf}, and \lstinline{.ebpf}.

Attachment-specific parameters are carried as profile arguments:

\begin{itemize}
    \item \lstinline{direction}: \lstinline{ingress}, \lstinline{egress}, or
    \lstinline{both};
    \item \lstinline{attach_type}: currently restricted to \lstinline{tc};
    \item \lstinline{interfaces}: a list of validated Linux interface names to analyzed;
    \item \lstinline{maps}: optional descriptors of expected maps;
    \item \lstinline{maps_required}: whether a query should resolve kernel map identifiers or not.
\end{itemize}

The optional actuator specifier \lstinline{asset_id} identifies the destination consumer in deployments where a producer addresses multiple actuators.

\subsection{Lifecycle semantics}

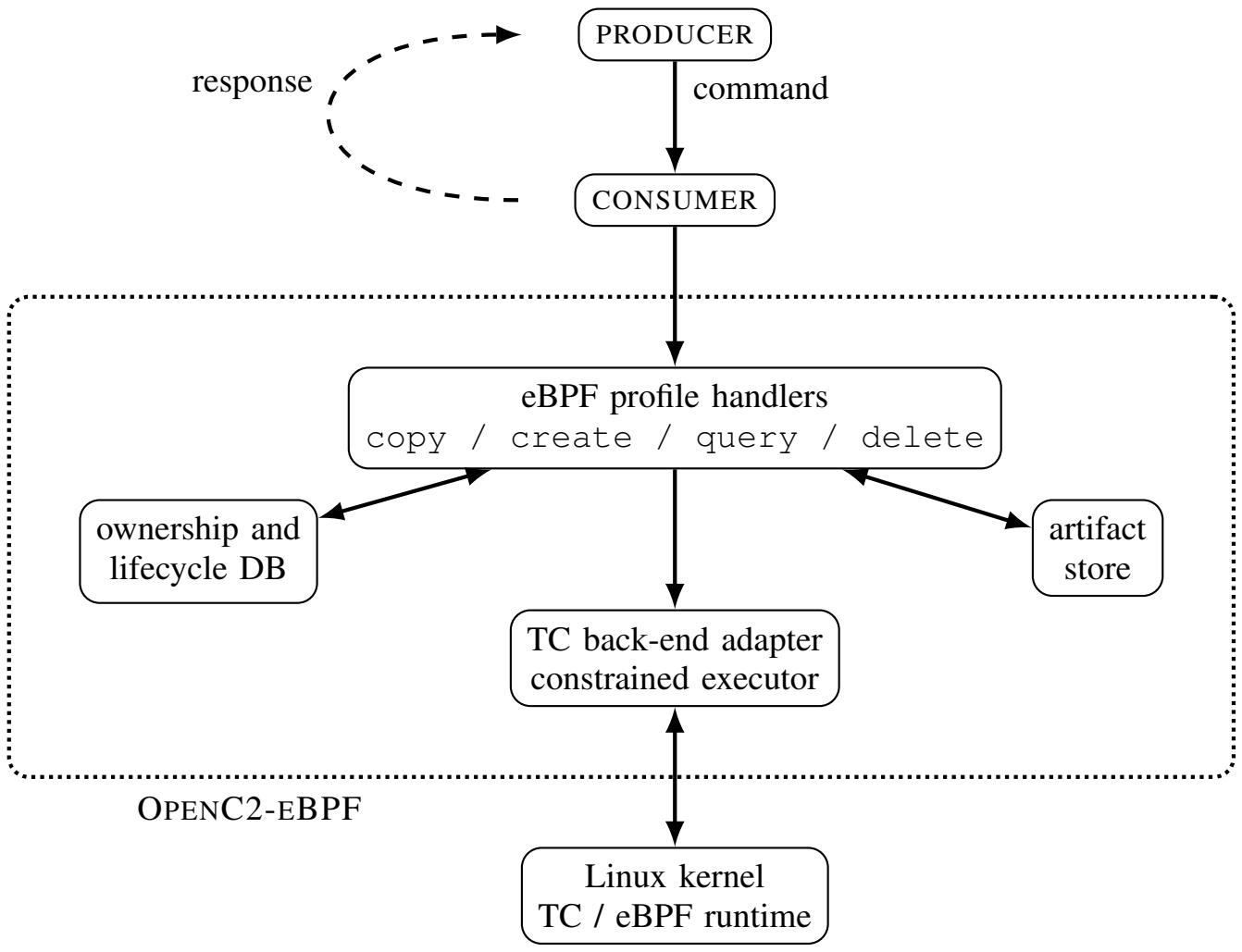
\begin{figure}[t]
    \centering
    \begin{tikzpicture}[
        font=\scriptsize,
        box/.style={
            draw,
            rounded corners,
            align=center,
        },
        smallbox/.style={
            draw,
            rounded corners,
            align=center,
        },
        arrow/.style={->,>=latex,thick},
        biarrow/.style={<->,>=latex,thick},
    ]
    \node[box] (prod) {\textsc{producer}};
    \node[box, below=8mm of prod] (consumer) {\textsc{consumer}};
    \node[box, below=of consumer] (handlers) {eBPF profile handlers\\\texttt{copy / create / query / delete}};
    \node[smallbox, below left=3mm of handlers] (db) {ownership and\\lifecycle DB};
    \node[smallbox, below right=3mm of handlers] (store) {artifact\\store};
    \node[box, below=of handlers] (exec) {TC back-end adapter\\constrained executor};
    \node[box, below=of exec] (kernel) {Linux kernel\\TC / eBPF runtime};

    \draw[arrow] (prod) -- node[above right]{command} (consumer);
    \draw[arrow,dashed] ([xshift=-4mm]consumer.west) .. controls +(-18mm,0) and +(-18mm,0) .. node[above left]{response} ([xshift=-4mm]prod.west);
    \draw[arrow] (consumer) -- (handlers);
    \draw[biarrow] (handlers) -- (db);
    \draw[biarrow] (handlers) -- (store);
    \draw[arrow] (handlers) -- (exec);
    \draw[biarrow] (exec) -- (kernel);
    \node[
        draw,
        densely dotted,
        rounded corners,
        thick,
        fit=(handlers)(db)(store)(exec),
        inner sep=5mm,
        label={
            [font=\scriptsize\scshape]
            below left:OpenC2-eBPF
        }
    ] (actuator) {};
    \end{tikzpicture}
    \caption{Architecture of the OpenC2-eBPF prototype.}
    \label{fig:architecture}
\end{figure}

Figure~\ref{fig:architecture} shows the architecture of the prototype consumer. An OpenC2 producer sends commands to the consumer dispatcher, which validates and routes them to the corresponding lifecycle handler. The handlers interact with two persistent components: an artifact store that stores transferred eBPF objects and a lifecycle database that records ownership and attachment metadata. Operations that affect kernel state are delegated to a constrained TC executor, which translates validated requests into native \lstinline{tc} operations against the Linux eBPF runtime. Responses are then propagated back to the Producer through the dispatcher. This separation keeps OpenC2 command semantics, persistent state management, and privileged kernel execution in distinct components.

The lifecycle starts with a \lstinline{query} command on \lstinline{features}, which allows a Producer to discover the supported profile and its action--target pairs. A \lstinline{copy} command on
\lstinline{artifact} stages a source or compiled object and associates it with the authenticated Producer. A \lstinline{create} command on \lstinline{x-ebpf:eBPF_program} resolves the staged artifact, validates the attachment parameters, prepares the selected interfaces, and installs the
program. A subsequent \lstinline{query} retrieves the corresponding lifecycle records and may enrich them with live kernel information. Finally, \lstinline{delete} removes the selected attachment and updates the persistent state.

Listing~\ref{lst:create} shows an abbreviated request that attaches a stored
object to the ingress path of \texttt{eth0}. The target identifies the program,
whereas attachment parameters remain in \texttt{args}.

\begin{lstlisting}[language=json,
caption={Example of a \lstinline{create} command.},
label={lst:create}]
{
 "action": "create",
 "target": {"x-ebpf:eBPF_program": {
   "file": {"file_name": "monitor.o",
            "file_path": "/opt/ebpf/",
            "section": "tc"}}},
 "args": {"x-ebpf": {
   "direction": "ingress",
   "attach_type": "tc",
   "interfaces": ["eth0"]}}
}
\end{lstlisting}

\subsection{State management}

The consumer maintains persistent lifecycle metadata for each managed attachment, including its owner, artifact, interface, direction, section, and attachment type. This state complements the information available from \texttt{tc}, which does not preserve OpenC2-level semantics such as producer ownership.

State is updated only after the corresponding native operation succeeds. On \emph{create}, the consumer validates the artifact and attachment parameters, installs the TC filter, and then records the attachment. On \emph{delete}, it resolves the owned attachment, removes the corresponding filter, and updates the persistent state.

The prototype does not provide transactional consistency between kernel and persistent state. A failure occurring between these two updates may therefore leave them temporarily inconsistent. A production implementation should reconcile persistent records with the observed kernel state after restart.

\subsection{Conformance considerations}

Following the OpenC2 profile-development process \cite{openc2profileprocess}, the proposed profile defines a small set of testable behavioral constraints. A conforming producer shall use only the
action--target pairs listed in Table~\ref{tab:matrix} and shall provide supported attachment parameters when required.

A conforming consumer shall validate artifact references and interface names before invoking native operations, reject unsupported attachment parameters, scope lifecycle operations to the authenticated producer, and report a state transition only after the corresponding native operation succeeds.

%% file: evaluation.tex
\section{Evaluation}\label{sec:evaluation}

This section evaluates the prototype along three dimensions: successful execution of the eBPF lifecycle, end-to-end command latency, and the additional control-plane cost introduced relative to direct TC operations.

\subsection{Research questions and methodology}

The evaluation process addresses three research questions:

\begin{enumerate}[label=\(\text{R}_{\arabic*}\), leftmargin=*]
    \item Can the prototype repeatedly complete a valid copy--create--query--delete lifecycle?
    \item What is the end-to-end latency of each profile operation?
    \item What additional latency is introduced by the OpenC2 control path relative to the corresponding native TC operation?
\end{enumerate}

In our tests, the producer and consumer ran on the same host, equipped with an Intel Core i7-8750H at 2.20 GHz and 15 GiB of RAM, running Ubuntu 24.04.4, Linux 6.17.0-29-generic, and Python 3.12.3.  OpenC2 commands were serialized as JSON and exchanged over HTTP using otupy\cite{repetto2025otupy}; the loopback interface was used as the eBPF attachment target. The use of a single consumer is a deliberate experimental-control choice rather than a deployment assumption. It removes cross-consumer contention, scheduling effects, and workload imbalance, allowing RQ2 and RQ3 to characterize the per-consumer cost introduced by the OpenC2 processing path. Consequently, the experiment establishes a controlled component-level baseline; it is not intended to establish fleet-level scalability or throughput under concurrent management operations.

The test artifact was a 15224 byte ELF eBPF object compiled with LLVM/Clang from a C program that records per-flow IPv6 flow Label statistics in a map. The program was attached to TC ingress on \lstinline{lo}, using section \lstinline{tc_flowlabel_stats}. Each measured iteration executed the ordered sequence \lstinline{copy}, \lstinline{create}, \lstinline{query}, and \lstinline{delete}. A \lstinline{query} on \lstinline{features} was measured separately within the same iteration.

We discarded the first 5 warm-up iterations, followed by 30 recorded iterations. A monotonic high-resolution clock measured the complete producer-observed round trip, including serialization, local HTTP transfer, dispatch, native execution, response generation, and parsing.

\subsection{Lifecycle validation}

For RQ1, all five operations completed successfully in every recorded iteration, yielding 30/30 expected 200 (OK) responses per operation. This confirms that, under the evaluated success path, the prototype consistently maintained the required lifecycle state across copy, create, query, and delete
operations.

\subsection{Latency}

Table~\ref{tab:latency} reports the end-to-end latency distributions, addressing $R_2$.

\begin{table}[ht]
    \centering
    \caption{End-to-end latency (in milliseconds).}
    \label{tab:latency}
    \footnotesize
    \setlength{\tabcolsep}{3.0pt}
    \begin{tabular}{lrrrrr}
        \toprule
        \textsc{command} & \textsc{mean} & \textsc{median} & \textsc{SD} & \textsc{min} & \textsc{max}\\
        \midrule
        \lstinline{query features} & 17.676 & 16.866 & 3.537 & 12.715 & 31.262\\
        \lstinline{copy} & 135.421 & 127.074 & 36.193 & 93.571 & 276.659\\
        \lstinline{create} & 40.386 & 35.892 & 14.335 & 31.092 & 100.473\\
        \lstinline{query} programs & 17.743 & 16.443 & 5.135 & 12.081 & 38.841\\
        \lstinline{delete} & 44.288 & 42.859 & 4.961 & 37.225 & 59.248\\
        \bottomrule
    \end{tabular}
\end{table}

The two \lstinline{query} operations exhibit comparable latency, whereas mutating operations are moderately slower. \lstinline{create} also shows higher variability than \lstinline{delete}. Artifact transfer is the most expensive operation by a clear margin.

To complement the descriptive latency statistics, Table~\ref{tab:ci} reports exploratory 95\% confidence intervals for the mean latency of each operation. The intervals were computed using the Student-$t$ distribution with 29 degrees of freedom and quantify the uncertainty associated with the estimated means.

\begin{table}[ht]
    \centering
    \caption{Exploratory 95\% confidence intervals for mean latency.}
    \label{tab:ci}
    \footnotesize
    \setlength{\tabcolsep}{6pt}
    \begin{tabular}{lrr}
        \toprule
        \textsc{operation} & \multicolumn{2}{c}{\textsc{latency (ms)}}\\
        \cmidrule(lr){2-3}
        & \textsc{lower bound} & \textsc{upper bound}\\
        \midrule
        \lstinline{query features} & 16.36 & 19.00\\
        \lstinline{copy}           & 121.91 & 148.94\\
        \lstinline{create}         & 35.03 & 45.74\\
        \lstinline{query} programs & 15.83 & 19.66\\
        \lstinline{delete}         & 42.44 & 46.14\\
        \bottomrule
    \end{tabular}
\end{table}

The confidence intervals confirm the pattern observed in the descriptive statistics. The query operations and \lstinline{delete} exhibit comparatively narrow intervals, suggesting that their mean latencies are estimated with reasonable stability under the tested conditions. In contrast, \lstinline{copy} and, to a lesser extent, \lstinline{create} exhibit wider intervals, reflecting greater variability in these operations. These results indicate that artifact transfer is the least stable operation in the current implementation, while \lstinline{query}-related latencies are more consistent.

\lstinline{copy} differs from the other lifecycle operations in that it also materializes an artifact in the consumer-managed artifact store and computes its integrity digest. File-system activity, serialization and transfer of the artifact, and checksum computation therefore constitute additional sources of latency that are absent or less prominent in the other operations. These mechanisms provide plausible explanations for the higher variability observed for \lstinline{copy}. Future profiling will separately measure message transfer and serialization, checksum computation, artifact-store I/O, and state-management costs.

\subsection{Control-plane overhead}

Table~\ref{tab:overhead} compares the OpenC2 measurements with direct TC execution. All native operations complete in less than 3 ms. Consequently, the OpenC2 path is substantially slower in relative terms, while the absolute increment remains between approximately 16 and 42 ms for the evaluated operations.

\begin{table}[ht]
    \centering
    \caption{Mean overhead relative to native \lstinline{tc} (in milliseconds).}
    \label{tab:overhead}
    \footnotesize
    \setlength{\tabcolsep}{3.3pt}
    \begin{tabular}{lrrrr}
        \toprule
        \textsc{command} & \textsc{native} & \textsc{OpenC2} & $\Delta$ & \textsc{factor}\\
        \midrule
        \lstinline{create} & 2.841 & 40.386 & 37.545 & 14.2$\times$\\
        \lstinline{query} & 1.876 & 17.743 & 15.867 & 9.5$\times$\\
        \lstinline{delete} & 1.863 & 44.288 & 42.425 & 23.8$\times$\\
        \bottomrule
    \end{tabular}
\end{table}

The \lstinline{query} operation provides the closest approximation to the fixed cost of the control path because it performs little state mutation. The observed difference with respect to native \lstinline{tc} therefore reflects the combined cost of serialization, local HTTP communication, command processing, dispatch, state access, and response handling. The larger overhead observed for
\lstinline{create} and \lstinline{delete} is consistent with the additional state-management and filter-management work they perform. This decomposition is indicative rather than causal, as the experiment does not instrument the individual internal stages.

These measurements concern only the management plane. OpenC2 is not involved in packet processing and therefore introduces no data-path overhead in the evaluated setup. The results provide a local baseline for future remote and concurrent evaluations, rather than a latency service-level objective.

%% file: discussion.tex
\section{Discussion}\label{sec:discussion}

This section interprets the main findings of the evaluation, discusses the security implications of the proposed actuator, and examines the principal threats to validity.

\subsection{Interpretation of results}

The evaluation supports two main observations. First, the complete eBPF lifecycle can be expressed through standard OpenC2 actions, while eBPF-specific semantics remain confined to the target and its arguments. This keeps the producer-facing command model independent of the mechanism the consumer uses to execute the requested operation.

Second, the additional latency introduced by the OpenC2 control path remains small in absolute terms for local management operations. \lstinline{query} operations provide the closest estimate of the fixed control-path cost, whereas \lstinline{create} and \lstinline{delete} incur additional work related to attachment and persistent state management. Since the prototype does not instrument individual processing stages, these contributions cannot be isolated precisely.

The measured overhead applies only to lifecycle control. Once an eBPF program is attached, OpenC2 is no longer involved in packet processing and therefore does not affect the data path. The current results should thus be interpreted as a baseline for the management-plane cost of introducing a vendor-neutral control interface.

The relative overhead factors are large because the native \lstinline{tc} operations used as baseline complete in less than 3 ms. Thus, a fixed control-path cost of several tens of milliseconds translates into factors of 9.5× to 23.8×, even though the absolute increase is 15.9–42.4 ms. This distinction is important for deployment scenarios. For infrequent lifecycle operations, such costs may be acceptable because they do not affect packet processing after attachment. In high-churn environments, however, per-command costs can accumulate when many attachments and detachments are requested within short intervals.

\subsection{Security considerations}

The consumer processes remotely supplied commands while holding privileges sufficient to modify network processing. The prototype therefore constrains the native command surface rather than translating OpenC2 fields into arbitrary shell commands. Native utilities are invoked through the Python \lstinline{subprocess.run} function using argument vectors and without \lstinline{shell=True}. Command tokens are validated before execution to reject shell metacharacters, whitespace injection, and path-traversal sequences, while executable selection is restricted to an explicit allowlist containing \lstinline{tc}, \lstinline{ip}, and \lstinline{clang}. Artifact paths passed to the executor are resolved from consumer-managed state rather than directly from arbitrary remote input.

Table~\ref{tab:security} summarizes the main security-relevant threats, controls implemented by our prototype, and protections that remain the responsibility of a production deployment.

\begin{table*}[ht]
    \centering
    \caption{Security controls and residual requirements.}
    \label{tab:security}
    \footnotesize
    \setlength{\tabcolsep}{4pt}
    \begin{tabular}{p{3.1cm}p{5.0cm}p{8.0cm}}
        \toprule
        \textsc{threat} & \textsc{prototype control} & \textsc{remaining controls}\\
        \midrule
        command injection &
        shell-free argument-vector execution, token validation, path constraints,
        and executable allowlist &
        parser and validator fuzzing; preferably replace textual CLI interaction
        with typed native APIs\\
        cross-producer access &
        producer-scoped lifecycle records and ownership checks on \lstinline{query}/\lstinline{delete} &
        strong producer authentication and authorization over actions, artifacts,
        interfaces, hooks, and assets\\
        artifact tampering &
        MD5 integrity check during artifact transfer &
        collision-resistant digest bound to authenticated metadata, artifact
        signatures or attestation, and trust-policy enforcement\\
        malicious program behavior &
        mandatory kernel verifier checks before program admission &
        artifact provenance and authorization, least-privilege execution,
        capability restrictions, and runtime auditing\\
        state divergence &
        persistent lifecycle metadata updated after successful native operations &
        startup reconciliation with live kernel state and transactional or
        idempotent recovery\\
        transport and replay attacks &
        none in the local HTTP deployment &
        authenticated TLS, replay protection or request identity, and secure
        credential management\\
        \bottomrule
    \end{tabular}
\end{table*}

These controls reduce the attack surface of privileged command execution but do not provide end-to-end security. In particular, authentication and authorization, artifact authenticity, privilege separation, secure transport, and auditability remain deployment-level requirements.

The prototype currently uses an MD5 checksum during artifact transfer. This is sufficient for detecting accidental corruption but is unsuitable for adversarial integrity protection because MD5 no longer provides adequate collision resistance \cite{rfc6151}. A production design should instead use a
modern digest such as SHA-256 or SHA-512 and bind the artifact to a signature, attestation, or equivalent trust mechanism. Similarly, successful eBPF verification only establishes that the program satisfies the kernel verifier's safety constraints; it does not establish that the program implements behavior authorized by the operator.

\subsection{Threats to validity}

The following threats to validity delimit the conclusions that can be drawn from the experimental results.

\subsubsection{Internal validity}
Operations are executed sequentially within a stateful lifecycle, so the latency of one operation may be influenced by preceding operations. Warm-up iterations reduce cold-start effects, but the number of recorded samples is insufficient for detailed tail-latency characterization. Moreover, the native TC baseline is operationally equivalent, though not identical, to the execution path triggered through  OpenC2.

\subsubsection{Construct validity}
An HTTP 200 response indicates successful completion of the control operation but does not guarantee the semantic correctness of the eBPF program. The experiment does not inject traffic or verify the resulting map contents. Similarly, the measured OpenC2 overhead includes the otupy implementation, JSON serialization, local HTTP communication, dispatch, and state management, rather than just the cost of the OpenC2 language semantics.

\subsubsection{External validity}
The producer and consumer are co-located on the same host; the workload uses a single eBPF artifact and a single TC attachment type; commands are serialized; and only the valid lifecycle path is exercised. The results therefore do not directly generalize to remote deployments, concurrent producers, larger or verifier-intensive programs, different architectures, or other eBPF attachment mechanisms.

%% file: conclusion.tex
\section{Conclusion}\label{sec:conclusion}

This paper presented OpenC2-eBPF, an actuator profile and TC-based prototype for vendor-neutral lifecycle management of eBPF network programs. The profile represents capability discovery, artifact transfer, attachment, inspection, and detachment through standard OpenC2 actions and a typed eBPF
target. The prototype separates OpenC2 command processing from constrained native execution and maintains Producer-scoped lifecycle state.

The evaluation showed repeatable execution of the complete lifecycle and quantified the additional management-plane cost relative to native \lstinline{tc}. The results support the feasibility of using OpenC2 as a technology-neutral control interface for eBPF, while not establishing production readiness or scalability.

Future evaluation will consider physically separated producers and consumers under controlled network conditions, as well as multiple consumer nodes and concurrent producers. In addition to end-to-end latency, these experiments will measure throughput, queuing delay, tail latency (e.g., p95 and p99), and failure/retry behavior as lifecycle operation rates increase. We also plan to vary artifact size, eBPF attachment type, and program complexity to determine which costs are fixed and which scale with the managed artifact or workload.